\documentclass[12pt]{article}
\usepackage{graphicx}
\usepackage[colorlinks=true, urlcolor=Blue, linkcolor=Blue, citecolor=Blue, pdfborder={0 0 0}]{hyperref}
\usepackage[dvipsnames,table]{xcolor}
\usepackage{fullpage} 
\usepackage{setspace} 
\usepackage{authblk}

\usepackage[CaptionAfterwards]{fltpage}
\usepackage{booktabs}
\usepackage{lmodern}
\usepackage{amsmath,amssymb}
\usepackage{bm}
\usepackage{pdflscape}
\usepackage{tabularx}
\usepackage{booktabs}
\usepackage{array}
\usepackage{geometry}

\usepackage[numbers,super,sort&compress]{natbib}
\title{State of the Neuroimaging Multiverse}
\author[1,2]{Samuel Beaton, PhD}
\affil[1]{Pioneer Centre for SMARTbiomed, University of Oxford}
\affil[2]{Big Data Institute, Li Ka Shing Centre for Health Information and Discovery, Nuffield Department of Population Health, University of Oxford}
\author[3]{Camille Maumet, PhD}
\affil[3]{Univ Rennes, Inria, CNRS, Inserm, IRISA UMR 6074, Empenn ERL U 1228}
\author[2,4]{Thomas E. Nichols, PhD}
\affil[4]{Oxford Centre for Integrative Neuroimaging, FMRIB, Nuffield Department of Clinical Neurosciences, University of Oxford}

\date{December 17, 2026}

\begin{document}

\maketitle

\begin{center}
\small
\textbf{Corresponding author:} Samuel Beaton\\
\href{mailto:samuel.beaton@psych.ox.ac.uk}{samuel.beaton@psych.ox.ac.uk}
\end{center}

\begin{abstract}
\noindent Multiverse analyses consider a range of analytical options for a given dataset, including data processing, modeling and software choices. The motivation for multiverse analyses has grown out of concerns over analytical flexibility undermining trust in results, as well as an interest in exploring the space of data processing and modeling options. In this brief narrative review, we consider the historical context for multiverse analyses, and discuss three distinct areas of active research: multi-team multiverse studies, single analyst multiverse analyses, and statistical modeling of multiverse outcomes. We consider how these three themes are developed with research presented at the 2026 Annual Meeting of OHBM and point to areas where further research is needed.
\end{abstract}

\section{Introduction}\label{introduction}

As part of the ``State of the Brain" special issue offering perspectives from the 2026 Annual Meeting of the Organization for Human Brain Mapping (OHBM), this article considers the role of multiverse analyses, an important open science and reproducibility-focused tool. 
OHBM has a long tradition of contributing to open science. 
From the creation of the Open Science Special Interest Group (OS-SIG) over ten years ago to promoting transparency of reporting practices with the COBIDAS report \citep{nicholsBestPracticesData2017}, our field has demonstrated that practice can be collectively changed and improved. 
The study of analytical variation has been a recurring theme at OHBM, unsurprisingly as it sits at the crossroads of the interests of neuroscientists -- who care about the brain and the validity of their results -- and of methodologists -- who develop new methods to analyze brain data. 
As just two examples, OHBM 2005 featured the Functional Imaging Analysis Contest (FIAC) led by Jean-Baptiste Poline, a showcase of different analytic approaches on a common dataset, and OHBM 2022's symposium, ``What should we do with neuroimaging analytical flexibility?", had Angela Laird charging the audience to embrace the multiverse analytical variation\footnote{Her excellent talk, laced with Marvel Cinematic Universe references, remains a useful introduction to the area: ``\href{https://www.youtube.com/watch?v=syR0q_jzWTo}{Introduction to analytical flexibility, reproducibility, and links to meta analyses}".}

In this work we define multiverse analyses as investigations that consider a range of analytical options for a common underlying dataset. Multiverse studies have different objectives: They may focus on quantifying the variability found across analytical decisions \citep{kiarNumericalUncertaintyAnalytical2021}, on building consensus \citep{lefort-besnardStatisticalInferenceSame2025} or finding an optimum \citep{dafflonGuidedMultiverseStudy2022} or more simply to illustrate how different options can lead to different outcomes \citep{Glatard2015Reproduc}. Crucially, the considered alternatives must be \textit{``acceptable pipelines''} \citep{carpPluralityMethodologicalWorlds2012}: i.e. analytical approaches considered scientifically defensible for addressing a given research question. This excludes not only invalid pipelines, which produce incorrect results, but also approaches that fall short of established best practices where these exist.  

In this short narrative review we highlight the study of analytical variability through multiverse analyses in the field of human brain imaging. We begin with an introduction to analytical variation (Section \ref{the-garden-of-forking-paths}) and then consider neuroimaging work from multi-analyst (Section \ref{multi-analyst-multiverse-studies}) and single-analyst (Section \ref{single-analyst-multiverse-studies})   multiverse studies. We then highlight the current state of statistical modeling of multiverse outcomes (Section \ref{statistical-analysis-of-multiverse-outcomes}), before discussing recent trends, outstanding challenges, and opportunities for future research (Section \ref{discussion}). Throughout, we review how key publications have advanced multiverse research, with a focus specifically on how work presented at the OHBM 2026 Annual Meeting contributes to its further development.

\section{The Garden of Forking Paths}\label{the-garden-of-forking-paths}

Over 40 years ago economist Edward Leamer called out the problem of analytical variation \citep{leamerLetsTakeCon1983}. He notes how even a simple regression analysis of gross national product has essentially limitless options, from different
combinations of explanatory variables, to the choice of polynomial expansion or time lagging, etc. More recently, John Ioannidis' ``Why most published research findings are false'' \citep{ioannidisWhyMostPublished2005} brought the problem to a wide audience.
Among other issues, he points to flexibility of analytical methods as a factor that undermines the trust in a study's finding. 
Later described as ``vibration effects''  \citep{patelAssessmentVibrationEffects2015}, such flexibility is common with any modern biomedical data that requires successive data processing and analysis steps, each of which could vary and produce different final outcomes. 

Whether referred to as vibration effects, researchers' degrees of freedom \citep{simmonsFalsepositivePsychologyUndisclosed2011}, or the garden of forking paths \citep{gelmanStatisticalCrisisScience2014}, such analytical variation is a serious problem as it weakens the confidence you can have in any single published result. In particular, if a researcher sifts through analytical options and only presents the best result, a circularity bias will lead to an over-estimation of the strength of any effect \citep{vul_voodoo_2012}. These problems can be avoided with explicit data analysis plans crafted before data acquisition. 

Pre-registration is a formal approach to address this issue, submitting a study's analysis plans to peer review before conducting the research.  For example, see
Olsson-Collentine et al.\ \citep{olsson-collentineMetaanalyzingMultiversePeek2025a} for an illustration of the biases that can arise from analytic variation relative to a pre-registered result. Having a data analysis plan doesn't preclude creative and alternate analyses prompted by unexpected features in the data, but it puts a bright line around \emph{a priori} hypotheses, distinguishing them from hypotheses put forward after the data was collected. However, these approaches require selection of the pipeline (or a small set of pipelines) ahead of time.

Another approach is to undertake a pipeline optimization approach, explicitly searching over all variants to obtain the best configuration of data processing and analytical options for a given set of analyses. However, unless preliminary training data is available to use only for optimization, this  leads to the circularity problem. In path-finding work, Steve Strother and colleagues introduce the NPAIRS approach \citep{strotherOptimizingFMRIDataprocessing2004}. NPAIRS searches over methodological variants with a data-splitting strategy, seeking to minimize a noise component; circularity bias is avoided as the signal component is orthogonal to the noise. Pipeline optimization continues to be an active area, e.g.~for PET \citep{norgaardOptimizationPreprocessingStrategies2019} and fMRI connectivity \citep{luppiSystematicEvaluationFMRI2024}; and `optimized pipeline' tools like fMRIPrep \citep{estebanFMRIPrepRobustPreprocessing2019} take the opposite approach of defining a single optimal pipeline to be used for all studies instead as optimized on a project-by-project basis. 

Motivated by reproducibility concerns in psychology, Steegen et al.\ \citep{steegen_increasing_2016} propose examining a ``large set of reasonable scenarios" and coined the term \emph{multiverse analysis}. They use histograms and tables to present the variation found over different modeling scenarios.
Simonsohn et al.\ \citep{simonsohnSpecificationCurveAnalysis2020} introduce specification curve analyses, a multiverse analysis with an elegant visualization. 
A specification curve plots outcomes sorted by magnitude, shown atop a barcode plot that records the analytical variants of each analysis; if, for example, modeling variants that include a sex-by-age interaction have the largest outcomes, this will be quickly evident in the barcode. 
A closely related visualization is a multiverse plot, where the ordered estimates are replaced with a density plot, and bar code plots are replaced with heat maps of analytical option frequencies \citep{krahmerVisualizingVastnessGraphical2026}. See Figure \ref{fig:multiverse-outcomes} for examples of each type of plot presented at OHBM 2026.

\begin{FPfigure}
    \centerline{\includegraphics[
        width=\linewidth,
        height=\textheight,
        keepaspectratio
    ]{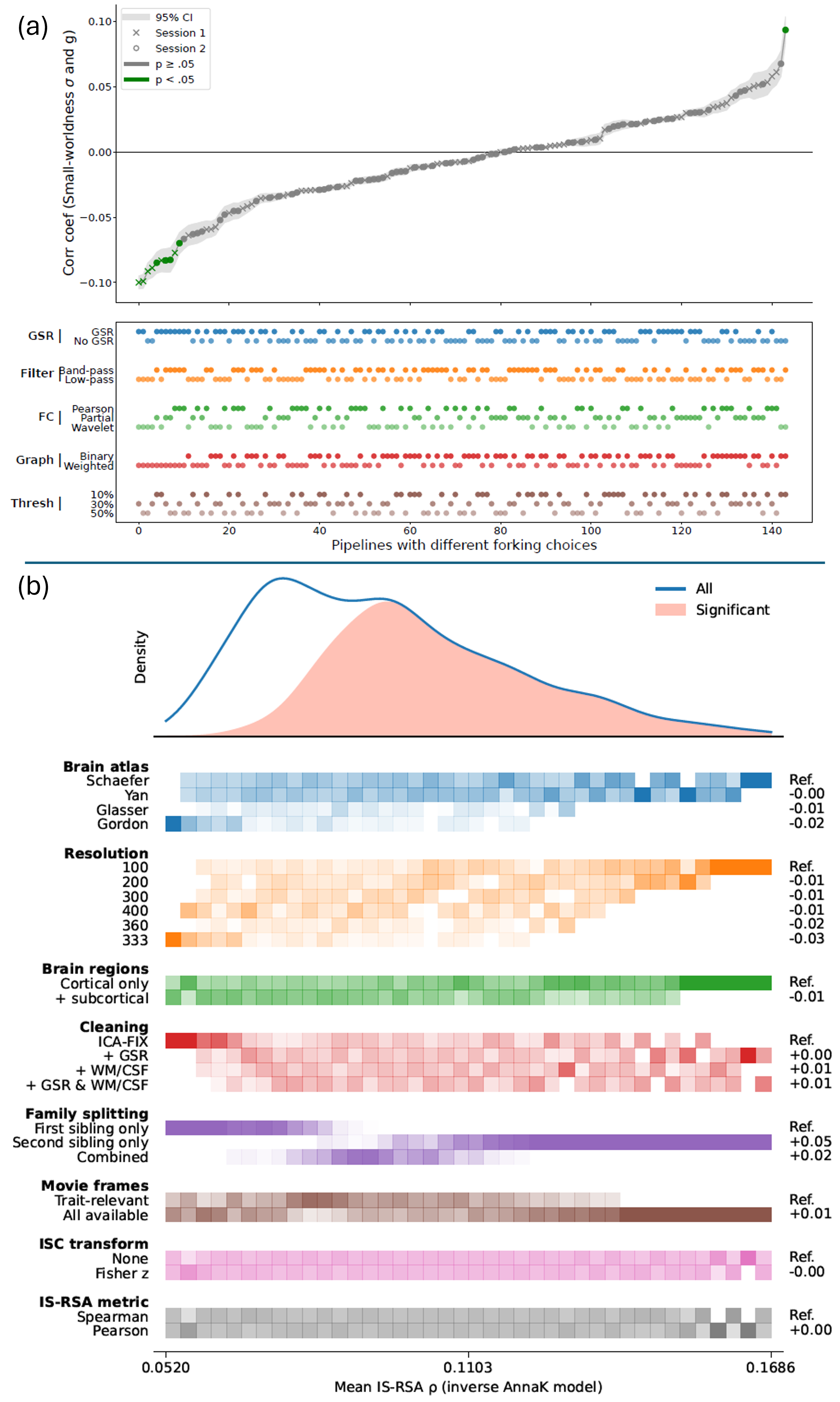}}
    \caption{\textbf{Examples of visualizations of multiverse outcomes presented at OHBM 2026.}
    (a) A classic specification curve from Jafri et al.\ \citep{Jafri2026OHBM0430}, showing correlations between brain-network small-worldness and general intelligence across 72 analytical pipelines evaluated in two independent scanning sessions. The upper panel displays the sorted estimated correlations, 95\% confidence intervals and statistical significance, while the lower panel identifies the analytical choices associated with each result. No one pipeline option has particularly strong influence on the outcome.
    (b) Multiverse plot from Burkhardt et al.\ \citep{Burkhardt2026OHBM2035} created using the Comet toolbox \citep{burkhardtCometToolboxImproving2026}. The plot shows the distribution of associations between neuroticism and movie-evoked brain activity heterogeneity across space and 1,440 analytical pipelines. The upper panel shows the distribution of effect estimates, with statistically significant results highlighted, while the lower panel illustrates how different analytical choices are distributed across the outcome space. The distributions suggest that some analytical decisions contribute more substantially to variation in effect estimates than others, with comparatively little variation associated with ISC transformation and IS-RSA metric.
    Both figures reproduced with the permission of the respective authors.}
    \label{fig:multiverse-outcomes}
\end{FPfigure}

Other authors have proposed vibration of effects analyses
\citep{patelAssessmentVibrationEffects2015} or multimodel analyses \citep{youngModelUncertaintyRobustness2017}, but these can be seen as multiverse variants that choose to focus on a particular type of analytical variation.  See Botvinik-Nezer and Wager\ \citep{botvinik-nezerReproducibilityNeuroimagingAnalysis2023} for a reproducibility-focused introduction to multiverse analyses for neuroimaging, Hoffmann et al.\ \citep{hoffmann_multiplicity_2021} for a cross-discipline introduction, Nepomuceno et al.\ \citep{nepomucenoUptakeImplementationMultiversestyle2026} for a recent comprehensive review of uptake across science, and Bertran et al.\ \citep{bertranManyAIAnalysts2026} for recent work on agent-driven multiverse analyses.

\subsection{Dimensions of Multiverse Analyses}\label{dimensions-of-multiverse-analyses}

\begin{table*}[ht]
\centering
\caption{Complementary classifications of multiverse research.}
\label{tab:multiverse-classification}
{\small
\renewcommand{\arraystretch}{1.25}
\setlength{\tabcolsep}{6pt}
\begin{tabular}{
    p{0.30\textwidth}
    p{0.62\textwidth}
}

\toprule
\multicolumn{2}{l}{\textbf{A. Analyst Structure}} \\
\midrule

\textbf{Multi-analyst multiverse} &
What results arise when independent analysts or teams
analyze the same data? \\
\arrayrulecolor{gray!25}\hline
\textbf{Single-analyst multiverse} &
What results arise when one research team systematically
varies analytical choices? \\

\arrayrulecolor{black}
\midrule
\multicolumn{2}{l}{\textbf{B. Analytical Stage to Vary}} \\
\midrule

\textbf{Measurement} &
How are measurements created from source data? \\
\arrayrulecolor{gray!25}\hline
\textbf{Data processing} &
How are measurements transformed before statistical
modeling? \\
\hline
\textbf{Modeling} &
How are the scientific questions of interest represented
statistically or computationally? \\
\hline
\textbf{Estimation \& inference} &
How are model quantities estimated and evidence assessed
within each analysis? \\

\arrayrulecolor{black}
\midrule
\multicolumn{2}{l}{\textbf{C. Multiverse Analysis Components}} \\
\midrule

\textbf{Analytical-space design} &
What analyses belong in the multiverse, how should they
be represented, and which should be evaluated? \\
\arrayrulecolor{gray!25}\hline
\textbf{Execution} &
How to run specified analytical alternatives? \\
\hline
\textbf{Visualization} &
How can analytical variability and its sources
be explored \& communicated? \\
\hline
\textbf{Analytical-space evaluation} &
Should some analytical alternatives be preferred
or avoided? \\
\hline
\textbf{Cross-analysis inference} &
What scientific conclusions are warranted across
the collection of analyses? \\

\arrayrulecolor{black}
\bottomrule
\end{tabular}
}
\end{table*}

It is useful to partition the multiverse analysis research in three different ways (Table \ref{tab:multiverse-classification}). First is analyst structure, whether multiple teams or a single team is involved in the work. Second, is the stage of analysis to vary. And third are fundamental components of a multiverse analysis. Each multiverse analysis has to address each to some degree, but methodological research may focus just on a few of these components.

A principal division exists between multi-analyst and single-analyst multiverse studies (Table \ref{tab:multiverse-classification}-A).  The former requires substantial effort and coordination, but attempts to sample the ecological variation of how different groups analyze the same data. The latter is more common, where a single team samples the space of analytical options.  We take these two approaches up in Sections \ref{multi-analyst-multiverse-studies} and \ref{single-analyst-multiverse-studies}, respectively.

Any given multiverse analysis may consider different stages of the analysis to vary (Table \ref{tab:multiverse-classification}-B).  Short et al.\ \citep{Short2026Multicurious} and Nepomuceno et al.\ \citep{nepomucenoUptakeImplementationMultiversestyle2026} identify 4 types, which we adapt here as: measurement, data processing, modeling, and estimation \& inference.  Measurement refers to how a given raw data source may be used to generate different core measurements of interest. For example a cognitive outcome measure might be computed different ways from raw questionnaire data; or the same magnetic resonance image may be reconstructed different ways from the same k-space data. Data processing covers the myriad types of transformations that can be applied to those measurements before modeling. For imaging data, this includes pre-processing operations ranging from motion correction and artifact removal to intersubject registration. Modeling covers the vast array of choices one has in relating the transformed measurements to variables of interest. For imaging analyses, typical choices include which nuisance variables like sex, age, intracranial volume to consider (and their interactions), but also encompasses the choice of linear model versus more flexible tree-based or neural network models.  Estimation and inference refers to different options for a given model. This includes the choice of software package to implement the same approach, or different parameters or options to set; e.g.~for a tree-based model, there are various tuning parameters to set (tree breadth and depth), or for a neural network there might be different architectures to consider. For inference on maps, one could consider voxel-wise and cluster-wise inference, or parametric versus resampling methods for computing p-values.

Finally, research on multiverse analyses may focus on one or more stages of the process (Table \ref{tab:multiverse-classification}-C).
The issue of analytical-space design must be considered in every multiverse analysis to some degree, including defining all the different analytical variants, filtering some variants as plausible/recommended, and possibly using a random subset of variants; research on developing taxonomies or latent-space representations of model variants also fits within this component. 
Another consideration is execution, how to practically run all the different variants considered.  
Once analyses are complete, visualization is an important step to understand how the results differ. 
Analytical-space evaluation refers to how researchers may select some variants to be preferred or specifically excluded on the basis of the outcome. 
And cross-analysis inference considers how to draw scientific conclusions over all pipelines, or how to quantify the robustness of a particular inference; we focus on this aspect in Section \ref{statistical-analysis-of-multiverse-outcomes}.

\begin{figure}[p]
    \centering
    \includegraphics[width=\linewidth]{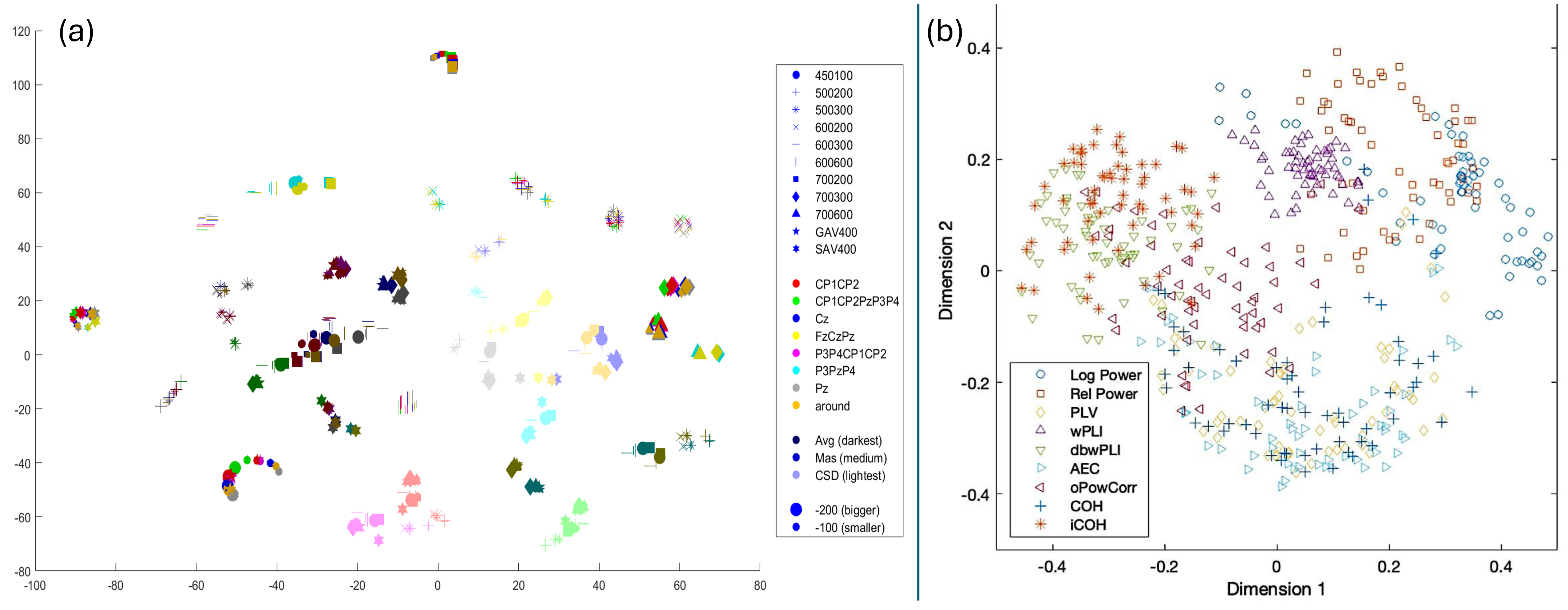}
    \caption{\textbf{Examples of low-dimensional representations of analytical spaces presented at OHBM 2026.}
    (a) Two-dimensional representation of 528 EEG pipelines from Short et al.\ \citep{Short2026OHBM2437}, using a t-distributed stochastic neighbor embedding based on pairwise Euclidean distances between late positive potential (LPP) difference scores across experimental conditions. The embedding illustrates similarities between pipelines, with marker shape, color, shade and size representing different analytical choices.
    (b) Two-dimensional representation of 540 EEG metrics from Song et al.\ \citep{Song2026OHBM0361,Song2026OSFPoster}, obtained using multidimensional scaling of distances derived from correlations between metrics across participants. Each point represents an EEG metric, colored and shaped according to measure type. Metrics cluster according to measure type (e.g.~power, phase synchrony, amplitude coupling), suggesting that these measures capture shared underlying sources of physiological variability.
    Both figures reproduced with the permission of the respective authors.}
    \label{fig:low_dimensional_spaces}
\end{figure}

Multiverse research thus encompasses a range of analytical spaces and objectives. At OHBM 2026, the types of analytical choices considered span data processing  \citep{Hollenbenders2026OHBM0749}, measurement \citep{Song2026OHBM0361} and modeling decisions \citep{Kohli2026OHBM2218}. Studies vary considerably in the extent of the analytical space explored, from tens \citep{Jafri2026OHBM0430} to tens of thousands of possible configurations -- with work by Jourdan et al.\ \citep{Jourdan2026OHBM2405} currently representing the investigation with the largest number of configurations explored. Other work aims to aid the exploration of these large spaces \citep{Kohli2026OHBM2218}, including low-dimensional representations; see Figure \ref{fig:low_dimensional_spaces} for two examples of latent multiverse visualizations from OHBM 2026. Some studies evaluate their defined analytical spaces exhaustively \citep{Park2026OHBM0578}, while others sample from much larger spaces \citep{Jourdan2026OHBM2405}. Table~\ref{tab:ohbm2026abstracts} summarizes the OHBM 2026 contributions discussed in this review, highlighting the analytical stages investigated and the principal methodological components addressed by each study.

\clearpage
\newgeometry{left=1.5cm,right=1.5cm,top=2cm,bottom=2cm}
\begin{landscape}
\begin{table}[p]
\centering
\caption{OHBM 2026 contributions to multiverse research included in this review. Full conference abstracts are available from the OHBM 2026 abstract collection on Zenodo \citep{OHBM2026ZenodoAbstracts}.}
\label{tab:ohbm2026abstracts}
\footnotesize
\renewcommand{\arraystretch}{1.4}
\setlength{\tabcolsep}{3pt}

\begin{tabularx}{\linewidth}{
    >{\raggedright\arraybackslash}p{2.4cm}
    >{\centering\arraybackslash}p{1.4cm}
    >{\raggedright\arraybackslash}X
    >{\raggedright\arraybackslash}p{3.8cm}
    >{\raggedright\arraybackslash}p{4.4cm}
}
\toprule
\textbf{Authors} &
\textbf{Abstract no.} &
\textbf{Title} &
\textbf{Analytical stages varied} &
\textbf{Multiverse components} \\
\midrule

Atay et al. &
3278 &
Real-world parameter preferences in task-fMRI pre-processing pipelines &
\textit{Data processing (surveyed)} &
Analytical-space design \\

\addlinespace

Burkhardt et al. &
2035 &
The Comet Toolbox: Improving Robustness in Network Neuroscience through Multiverse Analysis &
\textit{Data processing; measurement; modeling} &
Analytical-space design; execution \\

\addlinespace

Hollenbenders et al. &
0749 &
Reproducibility of Electroencephalography Biomarkers for Diagnosis of Major Depressive Disorder &
Data processing; measurement; modeling &
Cross-analysis inference \\

\addlinespace

Jafri et al. &
0430 &
Small-World Brain Network Topology and General Cognition: A Multiverse Robustness Analysis &
Data processing; measurement; modeling &
Cross-analysis inference \\

\addlinespace

Jourdan et al. &
2405 &
A systematic and large-scale exploration of analytical variability in task-fMRI &
Data processing; modeling &
Analytical-space design; analytical-space evaluation \\

\addlinespace

Kohli et al. &
2218 &
Quantifying Analytic Instability in Machine Learning for Alzheimer's Disease with AutoML-Multiverse &
Data processing; measurement; modeling &
Analytical-space evaluation; cross-analysis inference \\

\addlinespace

Park et al. &
0578 &
Clustering schizophrenia: across datasets, modalities, regions, and algorithms &
Measurement; modeling &
Analytical-space evaluation \\

\addlinespace

Song et al. &
0361 &
The Multiverse of EEG Metrics for Assessing Neurodevelopment &
Measurement &
Analytical-space design; analytical-space evaluation; visualization \\

\addlinespace

Waller et al. &
3275 &
Advancing harmonized analysis of functional neuroimaging cohorts with HALFpipe &
\textit{Data processing; modeling} &
Analytical-space design; execution \\

\addlinespace

Wyllie et al. &
0613 &
Which Atlas do I choose? Let the data speak! Automating pipeline and atlas selection. &
Measurement; modeling &
Analytical-space evaluation \\

\bottomrule
\end{tabularx}

\vspace{0.4cm}
\begin{minipage}{\linewidth}
\footnotesize
\textit{Note.} Analytical stages identify the stages varied in each study, while multiverse components indicate their principal methodological contributions, classified according to Table~\ref{tab:multiverse-classification}. Studies may address additional components that are not listed. Italicized entries in the analytical stages column indicate studies primarily developing software or surveying existing analyses; the analytical stages therefore refer to those supported or investigated rather than necessarily varied in a newly executed multiverse analysis.
\end{minipage}

\end{table}
\end{landscape}
\restoregeometry
\clearpage

\section{Multi-Analyst Multiverse Studies}\label{multi-analyst-multiverse-studies}

Having independent researchers use the same data and choose their own pipelines to accomplish a task is the best way to sample actual, hidden analytical variation in the literature. 
However, this is a laborious undertaking, requiring a well-curated and ideally unpublished dataset, recruitment of suitable scientific teams, and the integration or synthesis of the results. 
Closely related are mass replication projects, where different teams collect and analyze different experiments \citep{opensciencecollaborationEstimatingReproducibilityPsychological2015}; cooperative forking path projects, where different teams collect data on common experiment and openly discuss the best options at each step \citep{wackerIncreasingReproducibilityScience2017}; and  adversarial collaboration, where researchers collaborate to test the predictions of competing theoretical perspectives \citep{melloniAdversarialCollaborationProtocol2023}. 
Given the effort involved, understandably the multi-analyst multiverse studies is not a deep literature.

If we set aside contests or projects where there is a known truth or held-out data, we have to recognize the Genetic Analysis Workshops as ground-breaking \citep{maccluer1983genetic}, first held in 1981. 
These workshops use a common dataset with the goal of comparing methods and conclusions across teams. Referenced above, OHBM 2005's Functional Imaging Analysis Contest was similar in spirit.

Among projects that focus on comparing a precisely defined outcome, Silberzahn and Uhlmann's ``Many Analysts, One Data Set'' project is a pathfinder \citep{silberzahnManyAnalystsOne2018}. 
The study involves 29 teams using the same data to address a particular social science question: whether soccer player's skin tone was associated with the likelihood of receiving a red card. 
While most teams report evidence for the effect, 31\% report no significance and there is notable spread in the estimated effects.

The Neuroimaging Analysis Replication and Prediction Study (NARPS) extends this approach to task fMRI \citep{botvinik-nezerVariabilityAnalysisSingle2020}. 
Again using precisely defined outcomes, 70 independent teams submit yes/no answers to nine specific hypotheses, as well as  statistic maps, both unthresholded and thresholded. 
There is agreement for only 4 of 9 hypotheses, and the mean inter-map correlation ranges from 0.18-0.52. 
A surprising finding is that maps from a subset of teams correlate negatively with the majority of teams -- likely attributable to a mishap with a subtle design regressor orthogonalization required for the analysis.

A subsequent multi-analyst project examines diffusion MRI, where 42 teams use the same data to segment 14 white matter fascicles \citep{schillingTractographyDissectionVariability2021}. 
They find that variation in segmentation protocol is greater than inter-subject variability, and greater than could be explained by important methodological differences (i.e.~probabilistic vs.~deterministic tractography).

The EEGManyPipelines project \citep{trubutschekEEGManyPipelines2024} similarly extends the multi-analyst approach to EEG, recruiting 168 independent teams to investigate the effects of analytical choices on the robustness of scientific findings.
Paul et al.\ \citep{paulFrontalAlphaAsymmetry2025} use a cooperative forking path exercise to assess EEG frontal alpha asymmetry as a biomarker for approach motivation, finding that the measure fails to be reliably associated with personality traits.

To our knowledge there were no new multi-analyst projects presented at OHBM 2026.

\section{Single-Analyst Multiverse Studies}\label{single-analyst-multiverse-studies}

Single-analyst studies are much more feasible logistically. 
One early neuroimaging work to highlight the extreme size and complexity of model space is that of Carp\ \citep{carpPluralityMethodologicalWorlds2012}, who considers combinations of analytical and inference methods that produce 34,560 statistical maps. 
This work arguably sparked a renewed interest in methodological variation, and more focused investigations followed.

Another line of work has revealed the impact of different versions of the same software package \citep{gronenschildEffectsFreeSurferVersion2012, kabbaraSuccessfulReproductionLarge2023} and even the operating system \citep{Glatard2015Reproduc}. 
This led to systematic evaluation of the impact of finite precision rounding error \citep{kiarComparingPerturbationModels2020a}, with some connectome measures being remarkably unstable
\citep{kiarNumericalUncertaintyAnalytical2021}. 
Related work explores the variation due to different analysis software, on task fMRI \citep{bowringIsolatingSourcesPipelinevariability2022}, resting state fMRI \citep{Li2024Moving}, and structural MRI \citep{kharabianmasoulehInfluenceProcessingPipeline2020}.

At the OHBM 2026 meeting, several works were presented which addressed analytical variation, reflecting a recognition among researchers that scientific conclusions should be evaluated for robustness across alternative analytical choices. 
Jafri et al.\ \citep{Jafri2026OHBM0430} investigate the robustness of functional connectivity outcomes from fMRI data, finding that the correlations between small-world brain network topology and general intelligence are consistently weak across pipelines, demonstrating the way multiverse analysis can strengthen confidence in a null finding. 
Hollenbenders et al.\ \citep{Hollenbenders2026OHBM0749} investigate EEG alpha-band biomarkers for major depressive disorder, finding that predictive accuracy varies substantially across 2,376 pipelines. 
Working with structural MRI data, Park et al.\ \citep{Park2026OHBM0578} investigate the emergence of meaningful scientific findings within a large space of 10,440 clustering configurations, identifying which combinations of analytical choices yield the most consistent and clinically meaningful differentiation of different schizophrenia subtypes. 

A further challenge in multiverse analysis is the immense number of possible modeling options. 
Even with just a small number of analytical choices, there is a combinatorial explosion of analysis pipelines which cannot be exhaustively considered. 
One line of work considers how to define the collection, represent the different options, sample from these options, and efficiently execute the computations. 
One useful approach is active learning, introduced to neuroimaging by Dafflon et al.\ \citep{dafflonGuidedMultiverseStudy2022} to explore resting-state fMRI analysis options. 
In this approach, the multiverse of pipelines is mapped onto a low-dimensional space, clustered according to similarity. 
Iterative Bayesian optimization is then employed to guide pipeline selection and estimate performance on a prediction task, enabling the characterization of variation across the space without fitting a prediction model on every pipeline. 
Short et al.\ \citep{shortLostLargeEEG2025,Short2026OHBM2437} also apply active learning to explore the EEG analysis space, while Kristanto et al.\ \citep{kristantoLatentActiveLearning2023} extend the active learning approach to predict latent cognitive variables from graph-theoretical measures of functional connectivity. 

Work presented at the OHBM 2026 meeting also explores the challenge of navigating large analytical spaces. 
In work related to active learning, Kohli et al.\ \citep{Kohli2026OHBM2218} use Bayesian optimization to navigate a space of approximately 20,000 machine-learning pipelines, organized according to the similarity of their patient-level predictions rather than predictive accuracy alone. Using structural MRI and clinical data, the approach examines the instability of predictions for progression from mild cognitive impairment to Alzheimer's disease. Extending this approach, Wyllie et al.\ \citep{Wyllie2026OHBM0613} incorporate brain atlas selection as a fifth dimension into a four-dimensional latent space representing approximately 19,000 machine-learning pipelines, organized according to the similarity of their predictions. 
This enables joint optimization of atlas and modeling choices, demonstrating substantial variation in predictive performance across atlas-processing combinations in Alzheimer's disease classification tasks. As an alternative to Bayesian optimization, Jourdan et al.\ \citep{Jourdan2026OHBM2405} use the Universal Variability Language to formally represent a space of over 27,000 task-fMRI pipelines, from which they sample 504. They identify and exclude technically invalid pipelines before investigating analytical variability among the remaining valid alternatives, highlighting the importance of distinguishing pipeline validity from variability arising from scientifically defensible analytical choices.

Alongside direct exploration of large analytical spaces, other work focuses on developing tools to help researchers navigate and implement multiverse analyses. 
Kristanto et al.\ \citep{kristantoMultiverseDataPreprocessing2024} grapple with the complexity of analytical variation by defining a taxonomy and graph-based tool to help users navigate the analysis options. 
Similarly, Short et al.\ \citep{Short2025SMART} develop the Systematic Multiverse Analysis Registration Tool (SMART) to support the identification, justification and documentation of defensible analytical alternatives, including the refinement of the analytical space using predefined equivalence criteria.  
Meanwhile, work by Atay et al.\ \citep{Atay2026OHBM3278} presented at  OHBM 2026  complements this by examining which choices researchers actually make in practice. 
Analyzing task-fMRI data processing scripts collected from GitHub across AFNI, FSL and SPM, they identify variation in 17 of 109 available parameters, highlighting the influence of software defaults on researchers' analytical choices and providing an empirical basis for prioritizing parameters in future analyses. 

Supporting the exploration and execution of multiverse analyses, Germani et al.\ \citep{germaniHCPMultiPipelineDerived2025} share outputs from 24 pipelines applied to the HCP Young Adult task-fMRI dataset.
Recent work at the OHBM 2026 meeting presented by the ENIGMA consortium describes developments to their HALFpipe software, which facilitate the specification and efficient execution of multiverse analyses across large fMRI datasets \citep{Waller2026OHBM3275}. 

An underdeveloped aspect of multiverse analyses is the development of software frameworks to easily allow computation of many variants. Two notable efforts here are the Multiverse Sampling Tool for EEG \citep{shortLostLargeEEG2025, Short2026OHBM2437} and the Comet toolbox for time-varying fMRI connectivity \citep{burkhardtCometToolboxImproving2026}. Perhaps more encouragingly, we see examples of this software work being supported by practical tutorials to help researchers less familiar with multiverse analysis understand and implement these methods - see, for example, the Comet toolbox tutorial\footnote{\url{https://comet-toolbox.readthedocs.io/en/latest/sections/tutorials.html}} which draws on work by Cantone and Tomaselli\ \citep{Cantone2025Characterisation}.

A further challenge for multiverse inference is how to representatively sample analytical outcomes when the full space is too large to evaluate exhaustively. Building on Dafflon et al.\ \citep{dafflonGuidedMultiverseStudy2022}, Short et al.\ \citep{shortLostLargeEEG2025,Short2026OHBM2437} use their open-source Multiverse Sampling Tool to compare random, stratified and active learning approaches for sampling the EEG multiverse, finding that active learning best represents the full multiverse with small samples, while stratified sampling becomes more representative with larger samples.

\section{Statistical Analysis of Multiverse Outcomes}\label{statistical-analysis-of-multiverse-outcomes}

A distinct line of research concerns how to synthesize evidence across a multiverse of outputs. Given a multitude of outputs from a single dataset, how can we make inference on the core scientific question while avoiding circularity bias, maintaining false positive control and having calibrated uncertainty quantification?

Some works use established statistical methods to assess variation across analytical variants. Simonsohn et al.\ \citep{simonsohnSpecificationCurveDescriptive2015a} propose three established statistics to summarize the outcomes plotted on a specification curve: median estimate, proportion of outcomes significant, mean z-score (Stouffer's method). 
Inference on each of these is obtained with null sampling, a permutation test or nonparametric bootstrap depending on application, obtaining either \textit{p}-values or confidence intervals.
In neuroimaging, an EEG study of methodological variation in the ERP N100 signal uses repeated measures ANOVA and Bonferroni correction for pairwise comparison of pipelines \citep{soskicGardenForkingPaths2024,strzelczykThetaBetaRatio2026}. 
Studies of task fMRI \citep{demidenkoImpactAnalyticDecisions2024b} and resting state fMRI \citep{mullinReproducibilityRestingstateFunctional2025} have focused on stability of measures with the intra-class correlation. 

While Steegen et al.\ \citep{steegen_increasing_2016} emphasize the exploratory nature of multiverse analyses, they reluctantly suggest averaging \textit{p}-values from each pipeline.  
Unfortunately they do not acknowledge that average p-values can be invalid when the input values are dependent, as is the case for any multiverse analysis. 
Fortunately you only need to double an average p-value (and truncate at 1.0) to obtain a valid p-value \citep{choiAveragingPvaluesExchangeability2023}.
While valid, this “twice the average” rule is usually conservative, and this motivates more advanced approaches to combining multiverse outcomes that account for dependence.

Lefort-Besnard et al.\ \citep{lefort-besnardStatisticalInferenceSame2025} consider the test statistic outputs from each pipeline, e.g.~\textit{z}-scores, expanding on the `Same Data Meta Analysis' (SDMA) methods developed by Botvinik-Nezer et al.\ \citep{botvinik-nezerVariabilityAnalysisSingle2020}. They develop unweighted (sample mean, Stouffer's method) and generalized least squares (GLS) SDMA methods that account for full multivariate dependence; however they note that GLS can lead to unexpected and extreme weights for some pipelines. Delzant et al.\ \citep{delzantStructuralMRIAnalytic2026a} apply unweighted SDMA to structural MRI, finding that brain regions identified as significantly associated with phenotypes are sensitive to the choice of spatial reference space, highlighting an important source of analytical variability in multiverse inference.

Ozenne et al.\ \citep{ozenneSensitivityAnalysisPreprocessing2025a} develop a semiparametric approach to inference on multiverse outputs. Semiparametric statistics model the data with a combination of traditional parametric (e.g.~regression) and non-parametric (e.g.~random forest, deep neural network) components. Starting with an estimated effect and standard error from each pipeline, they develop a suite of estimators: Unweighted, weighted (by pipeline standard error), and GLS estimates of effect, as well as proportion of pipelines significant. Notably, they address the problem of extreme GLS weights with a constrained estimator.

The aims of inference across multiverse analyses can extend beyond formal statistical inference. For example, at OHBM 2026, studies assess the robustness of scientific conclusions \citep{Jafri2026OHBM0430,Hollenbenders2026OHBM0749}, characterize analytical instability \citep{Kohli2026OHBM2218,Jourdan2026OHBM2405}, and identify more informative analytical choices among scientifically defensible alternatives \citep{Song2026OHBM0361,Park2026OHBM0578,Wyllie2026OHBM0613}. Based on our classification of their primary inferential aims, these categories account for two (20\%), two (20\%) and three (30\%) of the ten OHBM 2026 abstracts included in this review, respectively. See Table \ref{tab:ohbm2026abstracts} for further categorization of the OHBM 2026 multiverse abstracts.

\section{Discussion}\label{discussion}

Multiverse research has increasingly moved beyond demonstrating the existence of analytical variability, towards understanding its structure and developing methods for its systematic exploration and interpretation. 
Building on approaches to defining, representing, navigating, and sampling large analytical spaces \citep{dafflonGuidedMultiverseStudy2022, Jourdan2026OHBM2405}, recent work has examined the relationships between analytical alternatives in terms of the information they capture \citep{Song2026OHBM0361} or the similarity of their predictions \citep{Kohli2026OHBM2218}. 
Meanwhile, developments in statistical inference across correlated multiverse outcomes \citep{lefort-besnardStatisticalInferenceSame2025} offer more rigorous approaches to drawing conclusions from analytical variability.
However, these developments also highlight an important consideration: the decisions involved in defining, sampling and interpreting a multiverse can themselves influence the conclusions drawn from it.

A central unresolved challenge concerns how the analytical space itself is defined. As argued by Del Giudice and Gangestad\ \citep{DelGiudice2021Traveler}, scientifically defensible analytical alternatives are not necessarily equivalent, and combining analyses that differ in their measurement, estimands or statistical precision may obscure meaningful differences between their outcomes. Recent work by Jourdan et al.\ \citep{Jourdan2026OHBM2405} illustrates a related challenge, identifying and excluding technically invalid task-fMRI pipelines before examining variability among the remaining alternatives. The practical importance of this issue is illustrated by Nepomuceno et al.\ \citep{nepomucenoUptakeImplementationMultiversestyle2026}, who find that only 3.9\% of 613 studies implementing multiverse-style analyses explicitly addressed the defensibility of analytical alternatives. The same review finds that formal statistical inference was used in only 10.5\% of studies, suggesting that explicit consideration of defensibility and the use of formal inferential methods remain relatively uncommon in published multiverse analyses.

A further challenge arises when the analytical space cannot be evaluated exhaustively, since the sampling strategy may influence conclusions about the distribution of outcomes across the full multiverse \citep{shortLostLargeEEG2025,Short2026OHBM2437}. Moreover, although methods for combining multiverse outcomes can facilitate statistical inference, aggregate estimates may conceal meaningful heterogeneity between analytical alternatives, particularly where different choices produce systematically different conclusions \citep{DelGiudice2021Traveler}. Thus, while multiverse analyses may help establish consensus across analytical alternatives, identifying where and why their outcomes diverge can be equally important for understanding analytical variability. Together, these challenges highlight the way that decisions made during multiverse construction and interpretation can introduce additional uncertainty.

We are pleased that an increasing amount of work in the field is being dedicated towards practical resources which may aid researchers in managing these challenges. Recent methodological guidance, including Short et al.\ \citep{Short2026Multicurious}, provides recommendations for systematically defining, conducting and interpreting multiverse analyses. Empirical investigations of researchers' analytical choices \citep{Atay2026OHBM3278} may further inform which decisions warrant attention in future multiverse analyses. Alongside tools supporting different stages of the analytical process, such as the Systematic Multiverse Analysis Registration Tool (SMART) \citep{Short2025SMART} and Comet \citep{burkhardtCometToolboxImproving2026}, plus developments to HALFpipe presented at OHBM 2026 \citep{Waller2026OHBM3275}, this work offers a foundation for systematic neuroimaging multiverse research. While integrating these approaches into accessible workflows remains an important opportunity and challenge, these resources also promote transparent and reproducible multiverse practice, in turn remaining consistent with a key tenet of multiverse research  \citep{steegen_increasing_2016}.

\section{Conclusions}\label{conclusions}

The growing methodological sophistication of neuroimaging multiverse research, evident in the broader literature and further illustrated by contributions presented at OHBM 2026, offers new opportunities to address analytical flexibility and its consequences for neuroimaging research. At their core, many multiverse analyses are conducted with reliability and reproducibility in mind. If their conclusions depend on decisions about the definition and sampling of the analytical space, and the interpretation of subsequent outcomes, we must ensure that these decisions are themselves transparent and scientifically defensible - thereby upholding OHBM's longstanding commitment to open science as multiverse research in neuroimaging continues to develop.

\subsection{Data and Code Availability}\label{data-availability}
No new datasets or analysis code were generated as part of this narrative review. The studies and resources discussed are cited throughout the manuscript.

\subsection{Conflicts of Interest}\label{conflicts-of-interest}

The authors have no conflicts of interest to declare.

\subsection{Funding}\label{funding}
S.B. was supported by the Pioneer Center for Statistical and Computational Methods for Advanced Research to Transform Biomedicine (SMARTbiomed), DNRF grant number P4. C.M. was supported by the National Research Agency under the France 2030 program [ANR-22-PESN-0007].

\subsection{Acknowledgments}\label{ack}
The authors would like to thank Sumbul Jafri, Micha Burkhardt, Cassie Short, and Anita Song for kindly granting permission to reproduce figures from their work in this review.

Several tools facilitated the searching and reading of OHBM 2026 abstracts including: The ``OHBM 2026 Atlas"\footnote{\url{https://abstractatlas.brainkb.org/ohbm2026}.} that includes semantic search, clustering and claim extraction; the ``OHBM 2026 abstracts"\footnote{\url{https://me-ica.github.io/ohbm-2026-multiecho}.} resource focused on multi-echo fMRI but which includes all abstracts; and OHBM's own abstract listing\footnote{\url{https://ohbm.floq.live/event/ohbm-2026/posters-with-category}.} which includes PDFs if uploaded by the author.

\subsection{Author Contributions}\label{credit}
\textbf{S.B.}: Conceptualization, Investigation, Methodology, Writing -- Original Draft, Writing -- Review \& Editing, Visualization, Project Administration. \textbf{C.M.}: Conceptualization, Investigation, Methodology, Writing -- Original Draft, Writing -- Review \& Editing, Supervision. \textbf{T.E.N.}: Conceptualization, Investigation, Methodology, Writing -- Original Draft, Writing -- Review \& Editing, Visualization, Supervision, Project Administration.

All authors reviewed and approved the final manuscript.

\subsection{Declaration of Generative AI and AI-Assisted Technologies}\label{declaration-of-generative-ai-and-ai-assisted-technologies}
ChatGPT (OpenAI) was used to assist in the literature review and structuring of this manuscript. All AI-assisted content was reviewed and revised by the authors, who take responsibility for the final manuscript.

\bibliography{refs_ama_submission}

\end{document}